\documentclass[preprint]{aastex701}

\usepackage{subcaption}
\usepackage{graphicx}
\usepackage{hyperref}
\begin{document}

\title{Searching for planetary normal modes in the rings of Uranus}

\author{Augustus Hahn}
\affiliation{University of Idaho}
\email[hide]{ahahn@uidaho.edu}

\author{Matthew Hedman}
\affiliation{University of Idaho}
\email[hide]{mhedman@uidaho.edu}

\author{Richard G. French}
\affiliation{Wellesley College}
\email[hide]{rfrench@wellesley.edu}

\begin{abstract}
The internal structure of Uranus has yet to be fully constrained, and one way to probe the planet's interior is to search for signatures of planetary normal-mode oscillations within its rings. These signals could be detectable as radial variations within the rings due to resonances between the ring-particles' orbital motion and the planetary oscillations. We conducted a search for signatures of these resonances within the inner rings, using the available stellar occultation data compiled by \textcite{French_2023}. Following the methods outlined in \textcite{Chancia_2017}, potential signatures were scored based on a combination of their estimated pattern speeds, amplitudes and fit statistics, as well as the proximity of predicted  normal-mode resonances to the observed ring location. This  analysis revealed that the most promising candidate signal from a planetary normal mode is a $m=-17$ pattern in the $\eta$ ring. This mode was found to have a pattern speed of 1232.0416 $\pm$ 0.0021$^{\circ}/$day and an amplitude of 0.311 $\pm$ 0.048  km using 61 ground based occultations and three Voyager 2 occultations of the $\eta$ ring. The pattern speed of this signal is consistent with predictions for structures generated by a resonance with a $\ell=|m|=17$ fundamental planetary normal mode. If this pattern is indeed due to a planetary normal-mode oscillation, then the observed properties of this pattern should help constrain the internal structure of Uranus.
\end{abstract}

\section{Introduction}
Falling in between the size of the terrestrial planets and the gas giants of Jupiter and Saturn, Uranus and its sibling Neptune represent a distinct type of planet in our Solar System \citep{Fletcher_2020}. Since they are located so far from the Sun, our understanding of these planets is still limited. However, there is currently a lot of interest in the Uranus system both because these sorts of planets appear to be relatively common around other stars \citep{Wakeford_2020} and because they can provide important insights into the origins and history of our own solar system \citep{Fletcher_2020, OWL}.  

One of the more puzzling aspects of the Uranus system is its rings. Uranus' ring system is dominated by nine exceptionally narrow rings designated as 6, 5, 4, $\alpha$, $\beta$, $\eta$, $\gamma$, $\delta$ and $\epsilon$ in order of increasing distance from the planet \citep{French_1988, French_1991}.
Collisions among the particles in each of these rings should cause them to disperse over time, thus some external force needs to be acting on the rings to keep them confined. Currently, the best understood method for confining narrow rings is gravitational shepherding by mean-motion resonances with Uranus' moons \citep{Goldreich_1987}. However, only the $\epsilon$ ring has known satellite resonances at both its inner and outer edges that could confine the ring \citep{Porco_1987, French_2024}. There are individual satellite resonances near the  $\delta$, $\gamma$, and $\eta$ rings that measurably perturb their shape \citep{Chancia_2017, French_2024}, but it is not yet clear whether these resonances alone can fully confine these rings \citep{Hanninen_1995, Goldreich_1995}.
Also, none of the inner five rings (4, 5, 6, $\alpha$ and $\beta$) are near any known satellite resonance, so some other process must be confining these rings.

As there are no obvious constraining resonances with moons, another possible explanation for how these rings are confined would be resonances with planetary normal mode oscillations. Planetary normal modes can produce time-variable asymmetries in a planet's gravitational field that can perturb ring particle orbits at appropriate resonant locations in a manner similar to satellite resonances. Indeed, resonances with planetary normal modes have been observed to produce density and bending waves in Saturn's rings similar to those generated by satellite resonances \citep{Marley_1993, Hedman_2013, Hedman_2014, French_2016, French_2019, Hedman_2019, French_2021, Afigbo_2025}. If a resonance with a planetary normal mode fell close enough to Uranus' narrow rings, it could potentially help confine them.

Theoretical calculations show that resonances with planetary normal modes can potentially occur in the vicinity of the Uranian rings \citep{Marley_1988, AHearn_2022, Mankovich_2025}.
For a given assumed internal structure and rotation state of the planet, each of the so-called fundamental normal modes (f-modes) oscillates at a specified frequency, and has a dominant angular degree $\ell$ and azimuthal wavenumber $|m|$. 
Each of these normal modes produces a periodic variation in the planet's gravitational field with the same azimuthal wavenumber $|m|$ and a pattern speed $\Omega_{p}$ that depends on both the planet's oscillation frequency and rotation rate. At locations where $\Omega_{p}$ is approximately $(|m|\pm 1)/|m|$ times the orbital mean motion $n$, these gravitational perturbations can significantly perturb the orbits of ring material, which we are able to detect using ring seismology. Note that the observable properties of the ring perturbations are relatively insensitive to the exact value of $\ell$, but the $\ell - |m| =0$ modes are expected to produce the strongest detectable signals.

At the moment, the internal structure of Uranus is too uncertain to precisely predict the frequencies of the normal mode oscillations or the exact locations of the resonances relative to the rings. Fortunately, besides confining the ring material, these resonances should also produce variations in the rings' radial position with the same azimuthal wavenumber and pattern speed.
Detailed measurements of the rings' shapes therefore can provide evidence as to whether any planetary normal mode resonances are affecting these rings. If such a pattern could be found, it would not only help explain how the rings are confined, it would also provide a precise measurement of the oscillation frequency for a planetary normal mode, which would help constrain Uranus' internal structure and rotation state \citep{Mankovich_2020, Mankovich_2025}.

Stellar occultations provide precise measurements of all the dense rings' radial locations at various longitudes over multiple decades. These occultations were recently collated into a common format that enables relatively subtle patterns generated by internal ring dynamics and weak satellite resonances to be identified \citep{Chancia_2017, French_2024}. We therefore conducted a search for any possible signatures of planetary normal modes that could still be hidden within the occultation data. This search has yielded one strong candidate for such a pattern, an $m=-17$ mode of the $\eta$ ring, which shall be denoted as H$_{-17}$ below (note the capital letter or number denotes the ring and the subscript denotes the mode).

In Section \ref{sec:Methods} below we outline the data set that was used for this study, how it was analyzed, and follow-up checks that were performed. Then in Section \ref{sec:results} we present the results of our survey and the best candidates for structures generated by normal modes within Uranus. Lastly, in Section \ref{sec:discussion} we summarize these results and discuss potential future work. 

\section{Methods} \label{sec:Methods}

For this study, we use the measurements of the Uranian ring positions derived from Earth-based occultations and occultation experiments performed by the Voyager 2 spacecraft compiled by \textcite{French_2023}, which is publicly available as \textcite{UOccBundle} on the PDS ring-moon systems node website.\footnote{\tt https://pds-rings.seti.org/pds4/bundles/uranus\_occs\_earthbased/} These data consist of estimates of the radial position of each ring $r$, along with the inertial longitude $\lambda$ where the star passed behind the ring and the time $t$ when the light from the star passed through the ring during each measurement. Each of these measurements was given a ``subjective quality index" rating from 0-5 as denoted in section 3.2.2 of \textcite{French_2023}. Where 0 indicates that no observation could be made, 1 denotes the best quality data with a high signal to noise ratio (SNR), and 5 is the lowest quality with a low SNR . For this analysis we used all data archived on the PDS node with a valid quality rating (excluding 0). If an occultation occurred but the ring event was unmeasurable, it was excluded from our analysis.

The specific occultation data used for each ring are provided in Table \ref{tab:data_used} in the Appendix. 

This study only examines the 4, 5, 6, $\alpha$, $\beta$ and $\eta$ rings. We did not consider the $\gamma$, $\delta$ and $\epsilon$ rings here because these three rings all exhibit complex variations in their locations and widths due to a combination of internal normal modes and resonances with satellites \citep{French_2024}, which would complicate this particular analysis. By contrast, previous studies of the 6, 5, 4, $\alpha$ and $\beta$ rings only showed a finite eccentricity, and the $\eta$ ring only showed a threefold symmetric pattern induced by a resonance with Cressida \citep{Chancia_2017, French_2024}. These modes have already been removed from the data by \citet{French_2024}. As in those earlier works, we searched for variations in the radial position of the ring with the following form:
\begin{equation}
r = a -A_m \cos(|m|\theta),
\label{eq:r}
\end{equation}
where $a$ is the mean radial position of the ring, $A_{m}$ is the amplitude of the perturbation, $m$ an azimuthal wavenumber, and $\theta$ is the pattern phase, which is given by the following function of inertial longitude $\lambda$ and time $t$:
\begin{equation}
\theta=\lambda-\Omega_p(t-t_0)-\delta_m,
\label{eq:theta}
\end{equation}
where $t_{0}$ is the reference epoch, which was set at UTC Jan 01, 1987 12:00:00, $\delta_{m}$ is the pattern phase at that epoch, and $\Omega_{p}$ is the pattern speed for the ring structure. For $m$-fold symmetric structure driven by a Lindblad-resonance that lies at a semi-major axis $a_{res}$, the pattern speed $\Omega_{p}$ is given by:
\begin{equation}
\Omega_p=\frac{m n_{res}-\kappa_{res}}{m},
\end{equation}
where $n_{res}$ and $\kappa_{res}$ are the predicted resonant mean motion and radial epicycle frequencies, given by:
\begin{equation}
n_{res}^2 = \frac{\mathcal{G}m_{p}}{a_{res}^3}\left[ 1+\frac{3}{2}J_2\left(\frac{R_p}{a_{res}}\right)^2-\frac{15}{8}J_4\left(\frac{R_p}{a_{res}}\right)^4 \right],
\end{equation}
and
\begin{equation}
\kappa_{res}^2 = \frac{\mathcal{G}m_{p}}{a_{res}^3}\left[ 1-\frac{3}{2}J_2\left(\frac{R_p}{a_{res}}\right)^2+\frac{45}{8}J_4\left(\frac{R_p}{a_{res}}\right)^4 \right].
\end{equation}
For the above equations $\mathcal{G}$ is the gravitational constant, $m_{p}$ is the mass of the planet, $R_{p}$ is the assumed planetary radius and $J_{2}$ and $J_{4}$ are the planet's standard gravitational harmonics. Note that we use a convention where $m$ (the azimuthal wavenumber) can be positive or negative, with positive $m$ corresponding to inner Lindblad resonances, where the pattern speed is slower than the local mean motion, and negative $m$ corresponding to outer Lindblad Resonances, where the pattern speed is faster than that of the local mean motion. For our calculations, we used constants consistent with \textcite{French_2024}. Specifically, we used the planetary gravitational mass $\mathcal{G}m_{p} =5793951.322$  km$^{3}$/s$^{2}$, the radius of Uranus $R_{p} = 25559.0$ km, and the gravitational harmonics $J_{2} = 3.510561 \times 10^{-3}$  and $J_{4} =-3.426361 \times 10^{-5}$ respectively. The apsidal precession is in units of $^{\circ}/$day and the semi-major axis of the rings is in units of km. The values for each of these rings can be found in Table~\ref{tab:Ring_AP_SA}. It should be noted that even though all values are provided in \citet{French_2023}, we opted to use the updated values found in \citet{French_2024}.

\begin{deluxetable}{ccc}[h!]
\caption{Apsidal precession and semi-major axis of rings}
\label{tab:Ring_AP_SA}
\tablehead{
\colhead{Ring} & \colhead{Apsidal Precession} & \colhead{Semi-major Axis}
}
\startdata
4    & 2.5980631 & 42571.1554\\
5    & 2.6715484 & 42234.9071\\
6    & 2.7619293 & 41837.1708\\
$\alpha$    & 2.1854715 & 44718.4632 \\
$\beta$    & 2.0309561 & 45661.0610\\
$\eta$    & 1.8107452 & 47176.0153
\enddata
\tablecomments{From \citet{French_2024} we used the following values for the apsidal precession and semi-major axis of each of the rings.}
\end{deluxetable}

For each ring, we first verified that the patterns with the $m$-value corresponding to the known structure within each ring were already removed from this data. For the eccentric rings 4, 5, 6, $\alpha$ and $\beta$ this corresponds to $m=1$, while for the $\eta$ ring this was $m=3$. We did not find any significant signal at the appropriate pattern speeds (parameters provided in Table \ref{tab:removed_modes}). This confirmed that the known modes were removed in \textcite{UOccBundle} so we could search for additional patterns in these residuals.

\begin{deluxetable}{rcccccc}[h!]
\caption{Normal modes removed from each ring}
\label{tab:removed_modes}
\tablehead{
\colhead{Ring} & \colhead{4}& \colhead{5} & \colhead{6} & \colhead{$\alpha$} &  \colhead{$\beta$} &\colhead{ $\eta$}
}
\startdata
Known Mode& 1 & 1 & 1 & 1 & 1 & 3 \\
 Pattern Speed $\Omega_{p}$& 2.598 & 2.672 & 2.762 & 2.185 & 2.0308 & 776.584 \\
RMSD& 0.2165 & 0.2258 & 0.2561 & 0.3404 & 0.3294 & 0.3251 \\
$a_{fit}$& 42571.318 & 42235.051 & 41837.329 & 44718.710 & 45661.239 & 47176.218\\
$A_{m}$& 45.264 & 80.278 & 42.512 & 33.941 & 20.194 & 0.536 \\
 $\delta_{m}$& -187.358& 108.301& -146.297& -178.854& 225.311& 5.404\\
\enddata
\tablecomments{All of these modes have been removed from the data sets available on PDS.}
\end{deluxetable}

We searched for additional patterns in each ring by taking the residuals and considering each value of $m$ between -25 and +25, excluding 0. Higher $|m|$ modes were not considered in order to avoid potential issues with signal aliasing that can occur when the number of data points is comparable to the pattern's wavenumber. For each $m$ for each ring, we computed an array of pattern speeds ranging over $1^{\circ}/$day  in $0.0005^{\circ}$/day steps around the predicted pattern speed for the appropriate resonance where $a_{res}$ equals the measured semi-major axis of the ring ($a_{fit}$ in Table~\ref{tab:removed_modes}). For each pattern speed, we computed the $\theta$ values for all the appropriate occultation using Equation~\ref{eq:theta}. We then fit the observed residual radii $r$ versus $\theta$ to Equation~\ref{eq:r} using scipy.optimize.curve\_fit \citep{scipy}, treating $a$, $A_{m}$ and $\delta_{m}$ as the fit parameters.\footnote{Note that due to the prior removal of the known patterns, the best-fit $a$ is now close to zero} In addition to these parameters, we also computed the root-mean-square deviation (RMSD) of the observed radii $r_{obs}$ from the predicted radii $r_{fit}$ for the best-fit values of $a$, $A_{m}$ and $\delta_{m}$ using the following equation: 

\begin{equation}\label{eq:rmsd}
        RMSD = \sqrt{\frac{\sum_{i=1}^{N}({r_{fit,i}-r_{obs,i}})^2}{N}}.
\end{equation}

Candidate resonant structures should have a low RMSD value and a high amplitude ($A_{m}$). Candidate signals should also have pattern speeds ($\Omega_{p}$) at or near the expected pattern speed for the semimajor axis of  that ring. Of course, random alignments can lead to solutions with low RMSD scores and high amplitudes, and in practice it is difficult to predict from first principles what the distribution of these parameters should be. However, we can use the observed distribution of these parameters across the specified range of pattern speeds for various values of $m$ to identify the most promising signals and assess their significance.

After identifying potential candidates, we performed additional analysis to verify whether these signals are indeed real ring features. This was important because the potential signals we observed were relatively weak.

For each of these candidate signals for each ring, we scanned across a wider range of pattern speeds to cover a range of up to $\pm$ 10$^{\circ}$/day from the expected resonance pattern speed location. Scanning over this wide of a range would allow us to ensure that we were scanning well outside the region of the ring. If there are no other pattern speeds with a RMSD score and amplitude comparable to that of the candidate signal, that would be evidence that the signal is a real feature in the data. However, if many other signals have comparable RMSD scores and amplitudes, then the minima is more likely to just reflect a chance alignment of stochastic variations in the positions. 

Finally, to quantify the magnitude of the gravitational anomaly required to produce the candidate pattern, we use the corresponding semi-major axis $a_{res}$ and amplitude $A_{m}$ to estimate the mass of a satellite needed to produce the resonance with the following expression \citep{SSD_M_D}:

\begin{equation}
    m_{sat}=\frac{3A_mm_p\left|a_{ring}-a_{res}\right|}{1.55a_{ring}^2}.
\label{eq:mass}
\end{equation}
This estimate is useful for comparing the candidate patterns with previously identified structures generated by satellite resonances, but it  is important to remember that this is only rough approximation of the mass associated with a planetary normal mode \citep{Hedman_2019, Hedman_2022, Afigbo_2025}. 


\begin{figure}[h!]
\centering
\includegraphics[width=.85\textwidth]{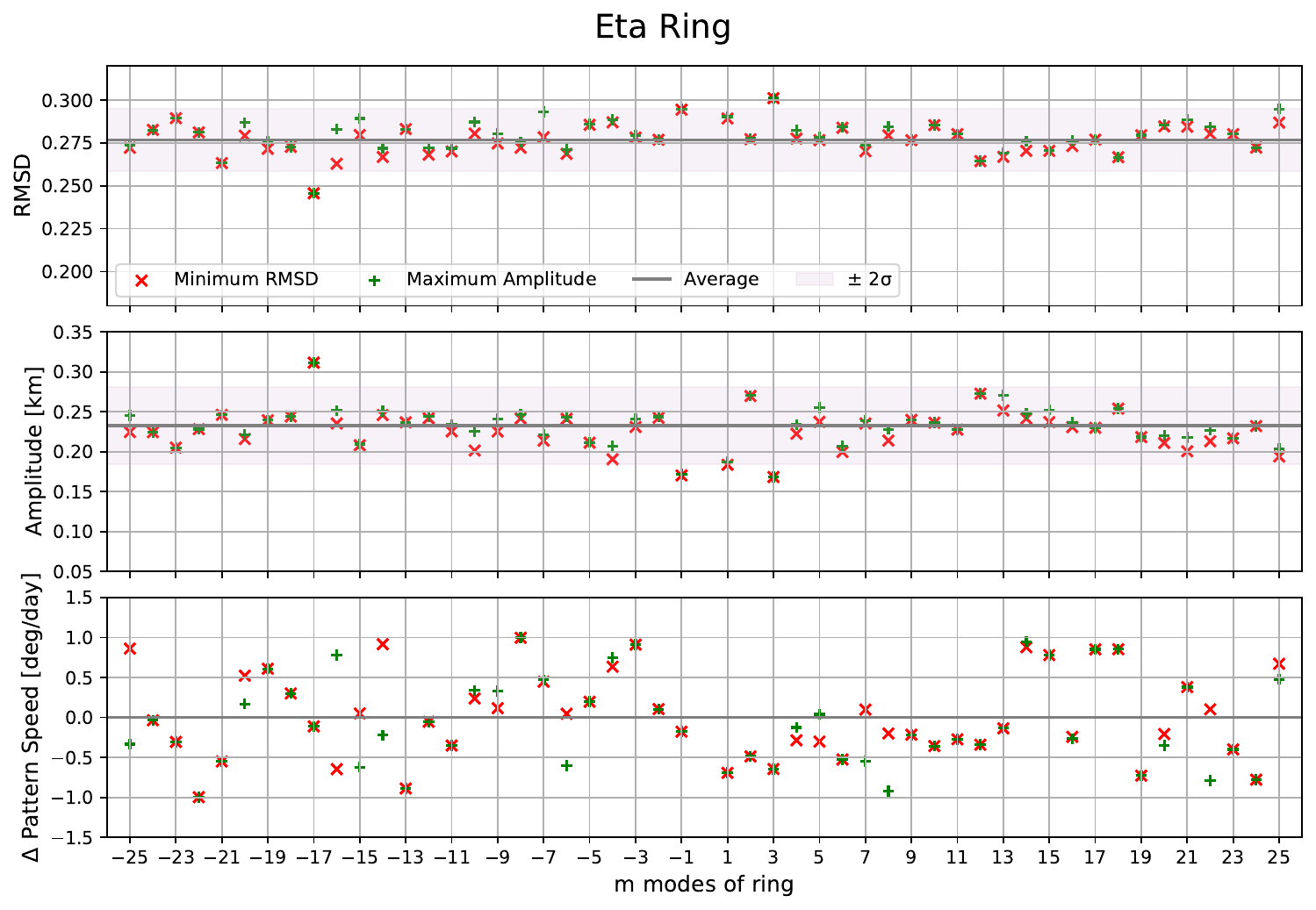}
\caption{Overview of the initial mode scans for the $\eta$ ring. For each value of $m$ in the ring, we scanned a range of pattern speeds within $\pm1^{\circ}/$day of the expected resonant pattern speed and identified the pattern speeds with the maximum amplitude and minimum RMSD. The amplitudes, RMSD values and pattern speed offsets for these two solutions are plotted above as a function of $m$ for each ring. The solutions with the highest amplitudes are denoted with a green pluses, while the solutions with the minimum RMSD scores are indicated with red crosses. The average RMSD score and amplitude is marked as a grey line and the shaded region denotes the region with $2\sigma$ of this mean. A real structure in the ring should have both a low RMSD score and a high amplitude. The difference in pattern speeds should fall near zero and the maximum amplitude and minimum RMSD solutions should have the same parameters.}
\label{fig:triple_eta}
\end{figure}

\begin{figure}
\centering
    \begin{subfigure}{0.85\textwidth}
        \includegraphics[width=\textwidth]{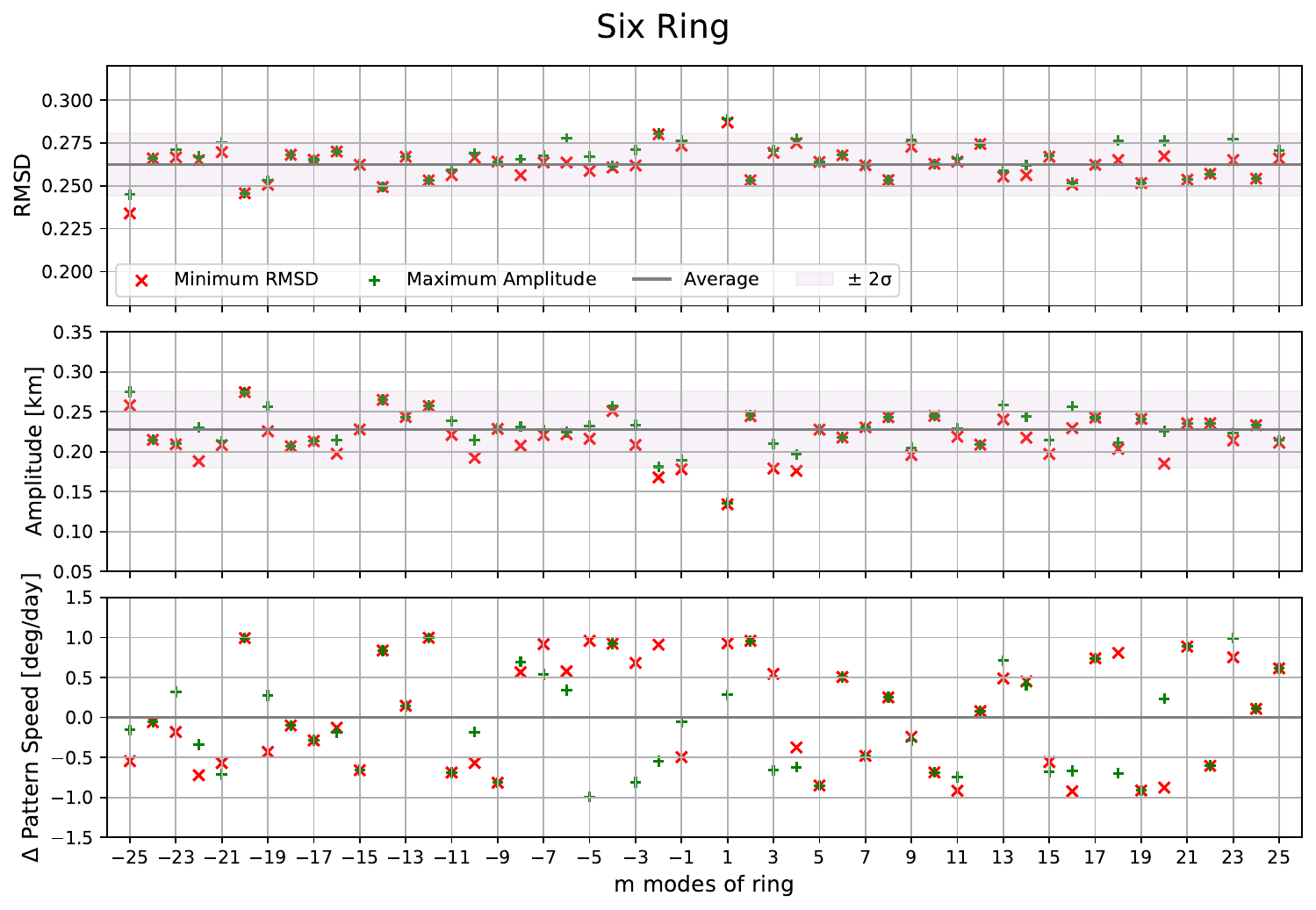}
        \caption{RMSD score, amplitude and pattern speed offset plots for the 6 ring}
        \label{fig:6_rmsd_amp}
    \end{subfigure}
    \hfill
    \begin{subfigure}{0.85\textwidth}
        \includegraphics[width=\textwidth]{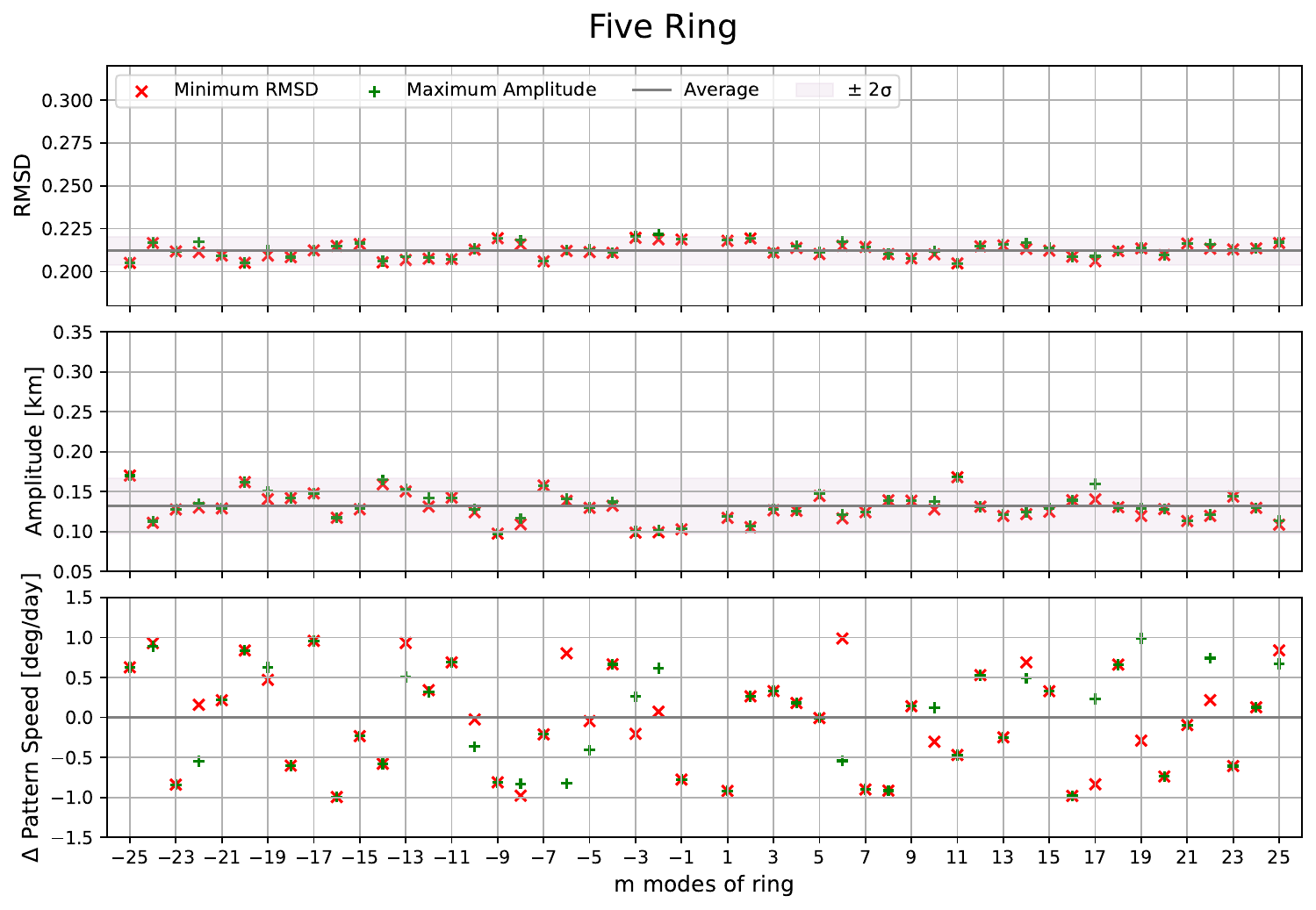}
        \caption{RMSD score, amplitude and pattern speed offset plots for the 5 ring}
        \label{fig:5_rmsd_amp}
    \end{subfigure}
\end{figure}

\begin{figure}
 \ContinuedFloat 
  \centering 
    \begin{subfigure}{0.85\textwidth}
        \includegraphics[width=\textwidth]{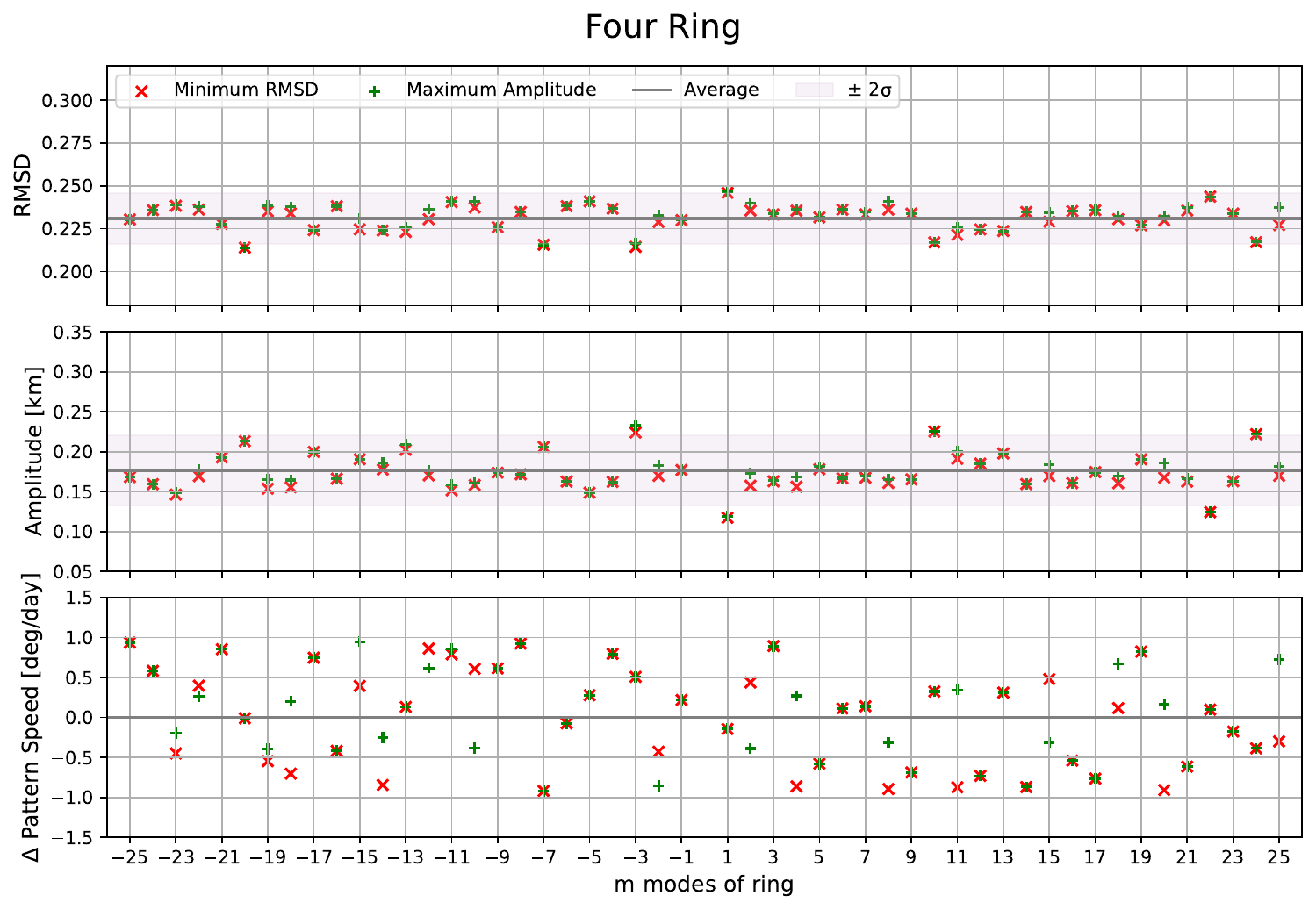}
        \caption{RMSD score, amplitude and pattern speed offset plots for the 4 ring}
        \label{fig:4_rmsd_amp}
    \end{subfigure}
    \hfill
    \begin{subfigure}{0.85\textwidth}
        \includegraphics[width=\textwidth]{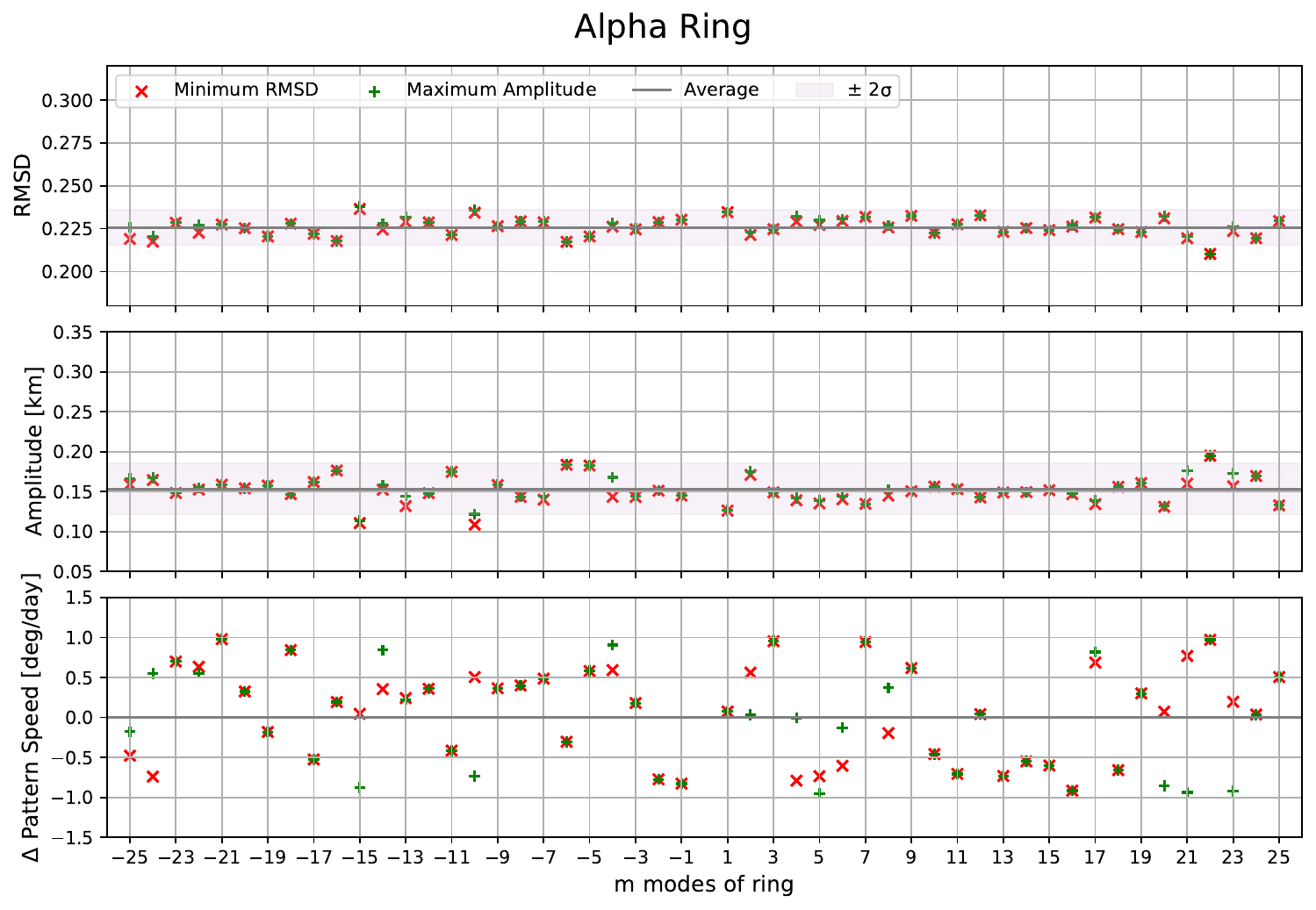}
        \caption{RMSD score, amplitude and pattern speed offset plots for the $\alpha$ ring}
        \label{fig:alpha_rmsd_amp}
    \end{subfigure}
\end{figure}

\begin{figure}
 \ContinuedFloat 
  \centering 
    \begin{subfigure}{0.85\textwidth}
        \includegraphics[width=\textwidth]{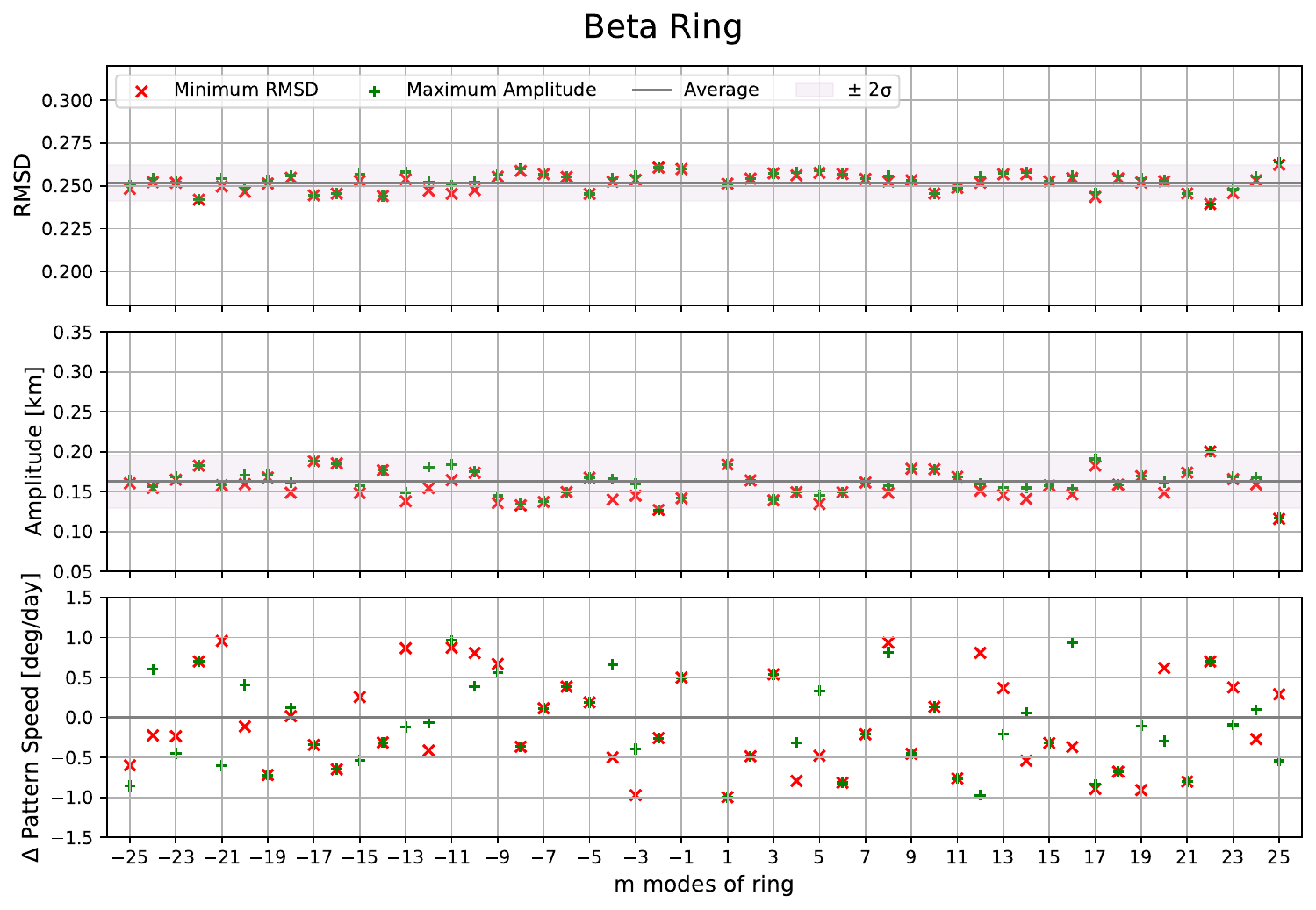}
        \caption{RMSD score, amplitude and pattern speed offset plots for the $\beta$ ring}
        \label{fig:beta_rmsd_amp}
    \end{subfigure}
\end{figure}

\begin{figure}
 \ContinuedFloat 
  \centering 
\caption{Overview of the initial mode scans for the other considered rings. See caption for Figure \ref{fig:triple_eta}}

\label{fig:TRIP_RMSD_AMP}
\end{figure}

\begin{deluxetable}{ccccc}[h!]
\tablewidth{0pt}
\caption{Average and Standard Deviation of Ring Modes
\label{tab:AvgSD}}
\tablehead{
\colhead{Ring} & \colhead{Average RMSD} & \colhead{2$\sigma$ RMSD} & \colhead{Average Amplitude} & \colhead{2$\sigma$ Amplitude}   
}
\startdata
6 & 0.262 & 0.0181 & 0.227 & 0.0482 \\ 
5 & 0.212& 0.00826& 0.132& 0.0346\\
4 & 0.231& 0.0148 & 0.176& 0.0440\\
$\alpha$ &0.226 & 0.0103& 0.153& 0.0320 \\
$\beta$ & 0.252& 0.0103& 0.162& 0.0331\\
$\eta$ & 0.276 & 0.0181 & 0.233& 0.0481 \\
\enddata
\tablecomments{The above table contains the averages and $2\sigma$ values of the RMSD and amplitude data found in Figures \ref{fig:triple_eta} and \ref{fig:TRIP_RMSD_AMP} as gray lines and shaded regions.}
\end{deluxetable}

\section{Results} \label{sec:results}
Figures~\ref{fig:triple_eta} and~\ref{fig:TRIP_RMSD_AMP} provide an overview of the initial scans within $\pm1^{\circ}$/day of the expected resonance's pattern speed as a function of $m$ for each ring. These plots show the amplitudes, RMSD scores and pattern speed offsets of the solutions for the maximum amplitude and minimum RMSD score. If a pattern with a given $m$ is present in a ring, then that $m$ should have an elevated amplitude and a reduced RMSD score relative to other $m$ values for that ring.
Additionally, this solution should have a pattern speed offset near zero because the strength of the perturbations falls off inversely with distance from the resonance. Since it is difficult to predict the distributions of these statistics, we instead calculated the mean and standard deviation of the observed values of the minimum RMSD score and the maximum amplitude across all values of $m$. These numbers are tabulated in Table~\ref{tab:AvgSD} and the $\pm2\sigma$ region around the mean values are shown as shaded bands in Figures~\ref{fig:triple_eta} and~\ref{fig:TRIP_RMSD_AMP}. Given that we computed 50 values of these statistics for each ring, we expect 2-3 to fall outside of these bands by chance. By contrast, the corresponding values of the pattern speed offsets have a relatively uniform distribution over the allowed range, so a solution where both the minimum RMSD score and maximum amplitude occur close to zero pattern speed offset provides further evidence that a candidate signal is real.

Based on these considerations, we did not identify any convincing candidate signals in the 5, 6, $\alpha$ or $\beta$ rings. For the 5 ring there are no signals with an RMSD score more than 2$\sigma$ below the mean, and the two cases with high amplitudes ($m=11$ and -25) have substantial pattern speed offsets. For the 6 ring, there is only one signal ($m=-25$) with an RMSD score more than 2$\sigma$ below the mean, but the pattern speeds that yield the lowest RMSD score and the highest amplitude are different. Also, the $m=-20$ signal in this ring, while having a elevated amplitude and low RMSD score, has a large pattern speed offset. Both the $\alpha$ and $\beta$ rings have a candidate signal at $m=22$ that exhibits a RMSD score over 2$\sigma$ below the mean and an amplitude over 2$\sigma$ above the mean. However, these signals also have very large pattern speed offsets, so neither of them is likely a real signal.

For the 4 ring, the situation is more complicated because there are a few potential candidate signals at $m=-20, -7, -3, +10$ and $+24$, all of which show reduced RMSD scores and elevated amplitudes. Among these, the $m=-20$ is particularly interesting because it also shows a very low pattern speed offset. However, when we scanned over a wider range of pattern speeds ($\pm 10^\circ$/day), this particular solution did not have an RMSD score and amplitude that were clearly outliers from the overall distribution. Hence, this candidate could merit further investigation, but we do not yet regard this signal as firmly detected.

\begin{figure}

    \begin{subfigure}{\textwidth}
    \centering
        \includegraphics[width=\textwidth]{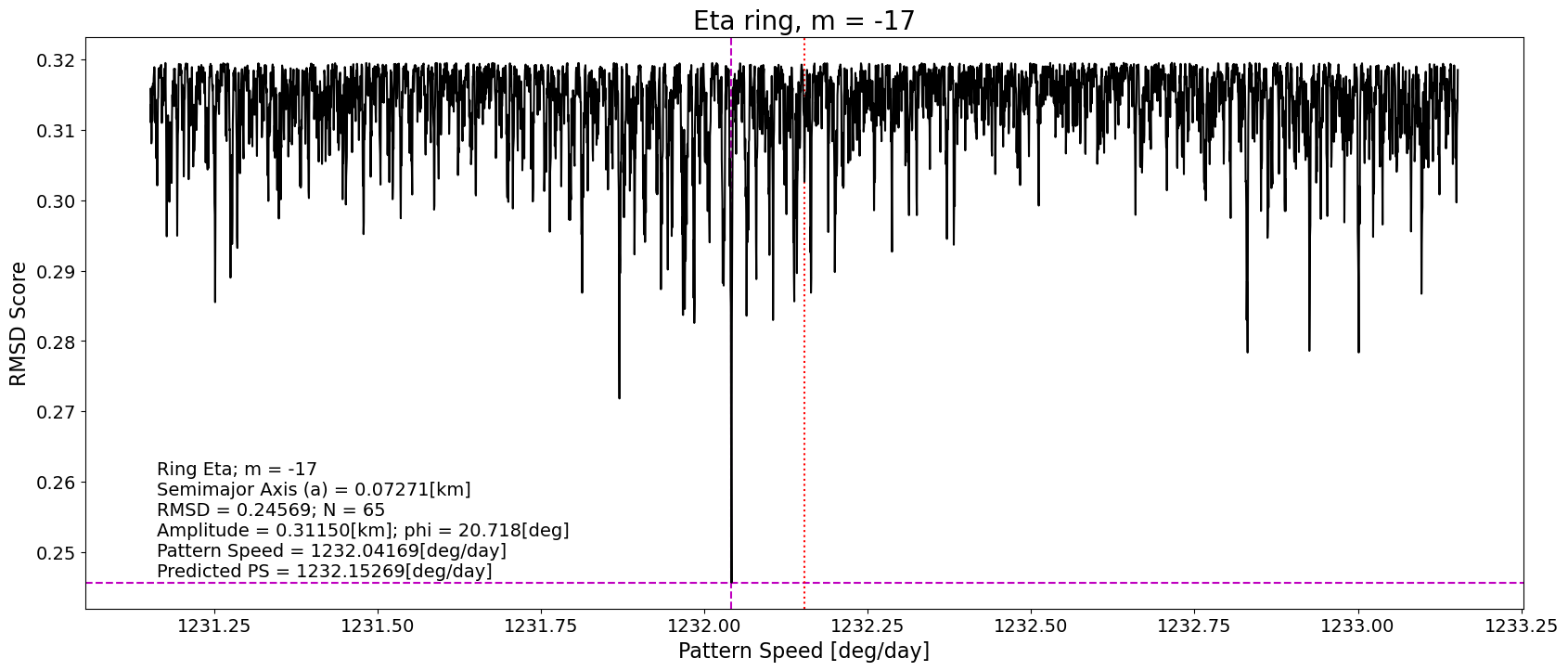}
        \label{fig:-17_rmsd_narrow}
    \end{subfigure}
    \begin{subfigure}{\textwidth}
    \centering
        \includegraphics[width=\textwidth]{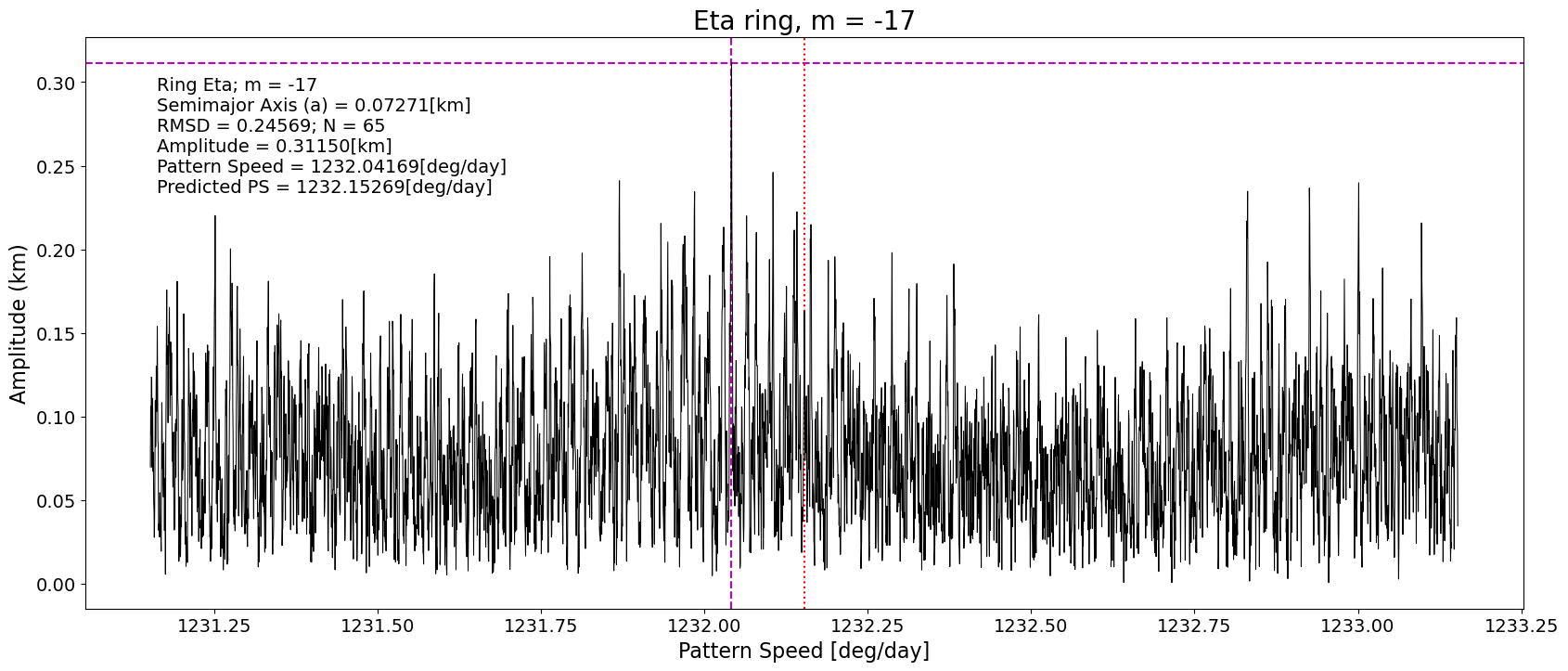}
        \label{fig:-17_amp_narrow}
    \end{subfigure}
\caption{Scans of the root mean square deviations (RMSD) and fitted peak amplitude ($A_{m}$) as a function of assumed pattern speed for the $\eta$ ring's H$_{-17}$ mode (that is, assuming $m=-17$). The top panel shows the RMSD for the fits to the ring normal modes within $\pm1^{\circ}/$day of the expected pattern speed, while the bottom plot shows the maximum peak fitted amplitude of the normal mode within the same range of pattern speeds. Interesting candidate signals would correspond to a low RMSD score and a high amplitude. In each of the plots, the vertical red line denotes the expected pattern speed of the mode with a resonance at the exact center of the $\eta$ ring, and the magenta lines indicate the pattern speeds and values of the lowest RMSD score and the highest amplitude for each of the respective plots. The text in each plot indicates the ring, the mode inspected, the number of occulations used, the best-fit pattern speed marked by the magenta lines, the predicted pattern speed marked by the red line, the minimum RMSD score and the best-fit parameters. Within these plots we have found that the pattern speed of 1232.042$^{\circ}$/day has the lowest RMSD score and the highest amplitude, falling within 2.83 $\pm$ 0.03 km of the center of the ring.  }
\label{fig:Narrow_-17}
\end{figure}

\begin{figure}
\centering
    \begin{subfigure}{\textwidth}
    \centering
        \includegraphics[width=\textwidth]{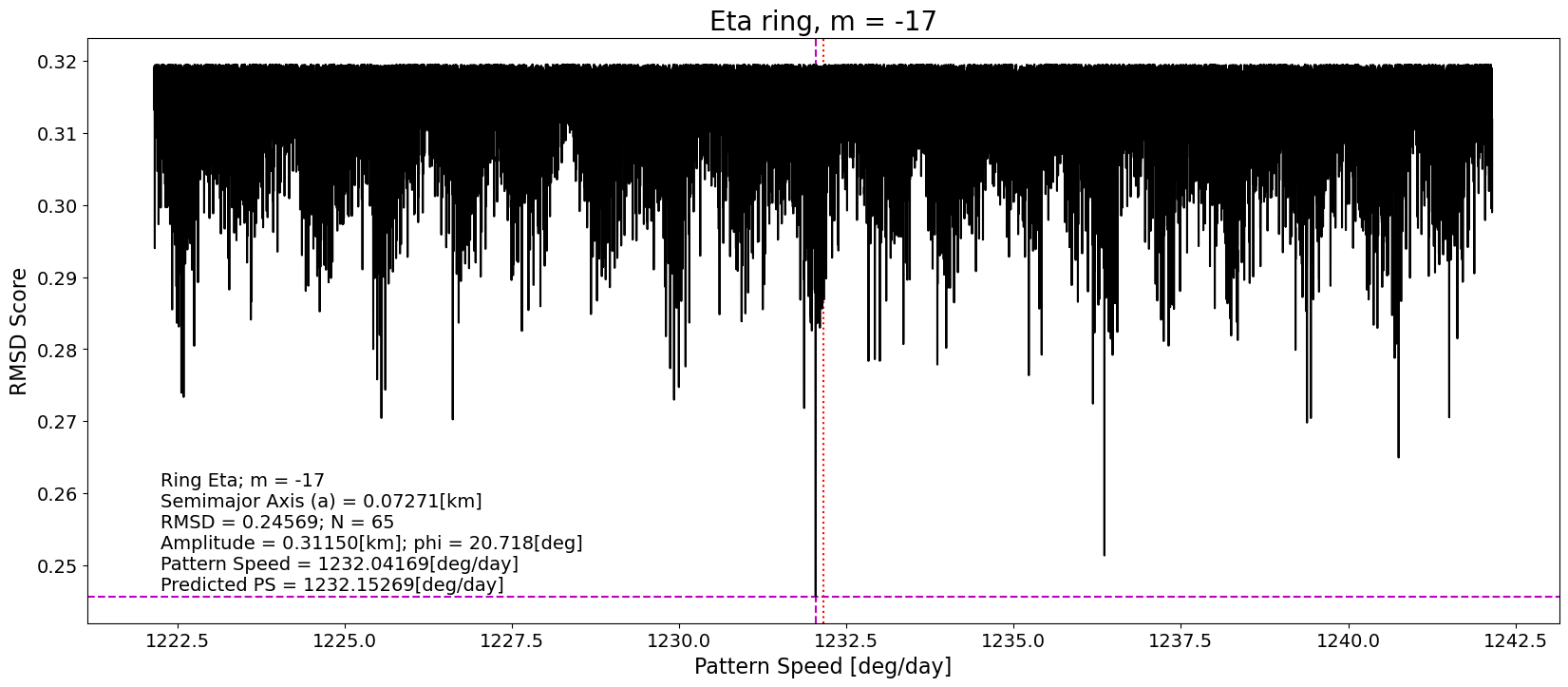}
        \label{fig:-17_rmsd_wide}
    \end{subfigure}
    \hfill
    \begin{subfigure}{\textwidth}
    \centering
        \includegraphics[width=\textwidth]{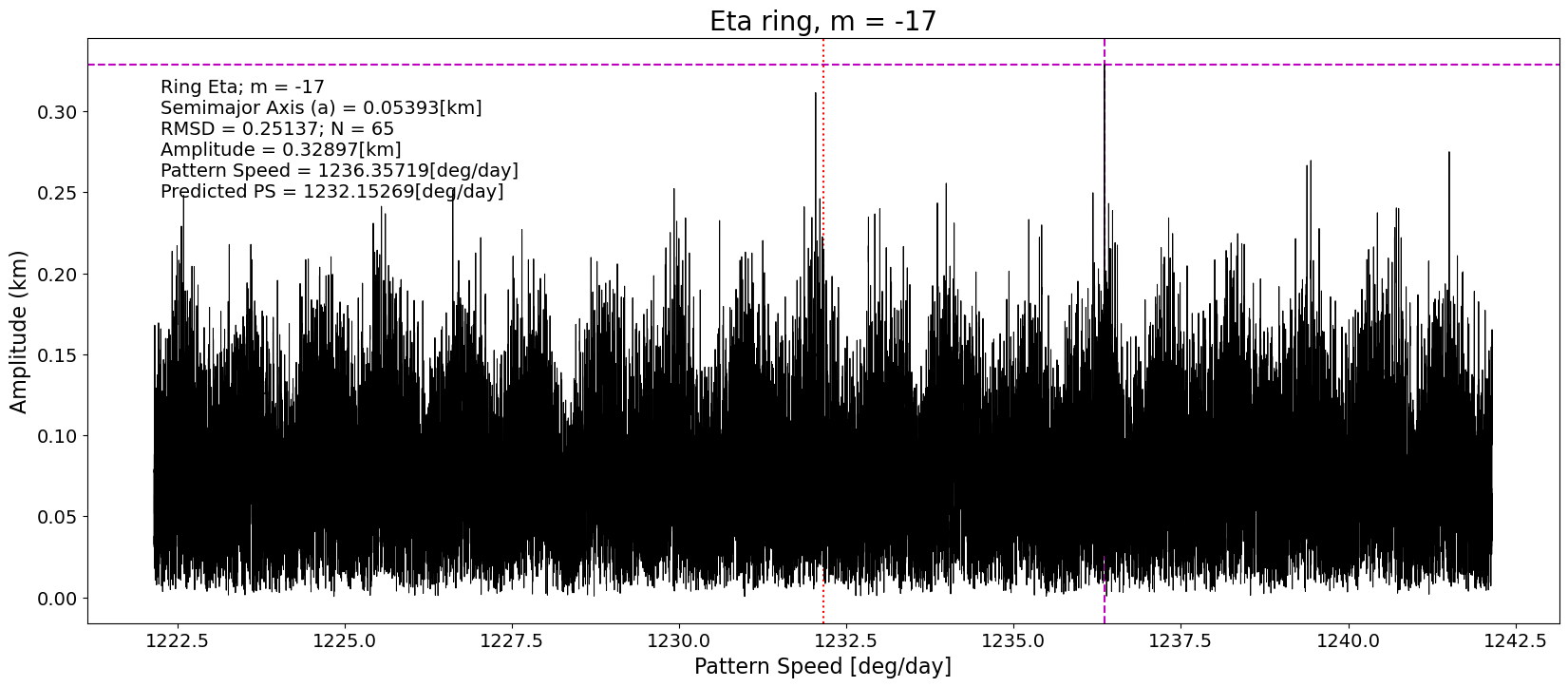}
        \label{fig:-17_amp_wide}
    \end{subfigure}
\caption{This figure shows the same information as Figure \ref{fig:Narrow_-17} except inspecting the pattern speeds within $\pm10^{\circ}/$day of the expected pattern speed. For the upper plot the pattern speed found in Figure~\ref{fig:Narrow_-17} (1232.042$^{\circ}$/day) once again has the lowest RMSD score in Figure~\ref{fig:Wide_-17}. The highest amplitude has moved to a pattern speed of 1236.357$^{\circ}/$day which corresponds to the pattern speed with the second lowest RMSD score.}
\label{fig:Wide_-17}
\end{figure}

\begin{figure}
\centering
    \begin{subfigure}{0.75\textwidth}
    \centering
        \includegraphics[width=\textwidth]{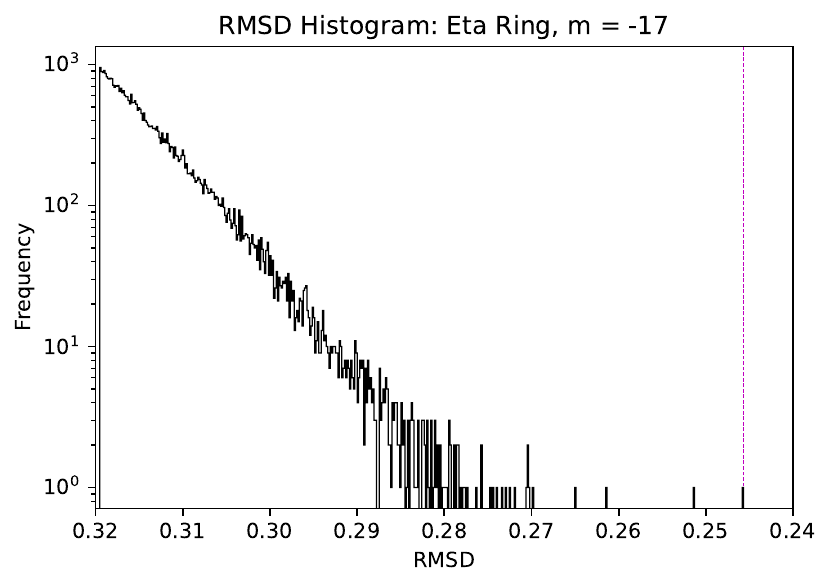}
        \label{fig:hist_rmsd}
    \end{subfigure}
    \hfill
    \begin{subfigure}{0.75\textwidth}
    \centering
        \includegraphics[width=\textwidth]{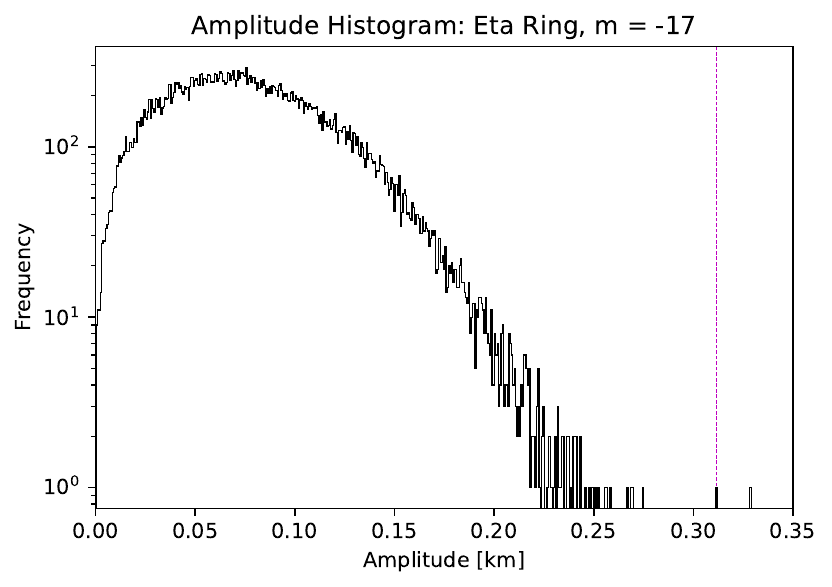}
        \label{fig:hist_amp}
    \end{subfigure}
\caption{Histograms of RMSD scores and amplitudes of the 20$^{\circ}$/day or $\pm$10$^{\circ}$/day scan in Fig 4. The horizontal axis indicates the RMSD score in the upper plot and the amplitude in the lower plot. The logarithmic vertical axis indicates the frequency of each RMSD score and amplitude. In both plots the vertical dotted marks the score and amplitude of the candidate signal at 1232.042$^{\circ}$/day found in Figure \ref{fig:Narrow_-17}. Just as we see in the scans the RMSD score and amplitude are clear outliers, with the pattern speed at 1236.357$^{\circ}$/day having a larger amplitude as seen by the highest marked amplitude. Both signals are clear outliers from the overall distribution of the RMSD scores and amplitudes}
\label{fig:hist}
\end{figure}

The most promising candidate for a planetary normal mode signal is the $m=-17$ mode in the $\eta$ ring (H$_{-17}$). Among all the potential modes in this ring, $m=-17$ not only has a minimum RMSD score that is clearly more than 2$\sigma$ below the mean, it also has a maximum amplitude that is clearly more than 2$\sigma$ above the mean. These are not independent variables, but such outliers should only occur only about once in Figure \ref{fig:triple_eta}, since we have approximately 50 data points for this ring this indicates that such outliers should only occur only about once across the 50 modes in this plot. Furthermore, the pattern speed offset is only around 0.1$^{\circ}$/day between the center of the ring and the resonance, which across the scanned region of 1$^{\circ}$/day from the resonance location, will only occur about 10\% of the time by chance, given the uniform distribution of this parameter elsewhere. 
This pattern, whose properties are summarized in Table~\ref{tab:Canadits_PS}  is therefore worth further investigation to determine whether a comparable combination of low RMSD score and high amplitude occurs at other pattern speeds.

\begin{figure}[h!]
\centering
\includegraphics[width=.6\textwidth]{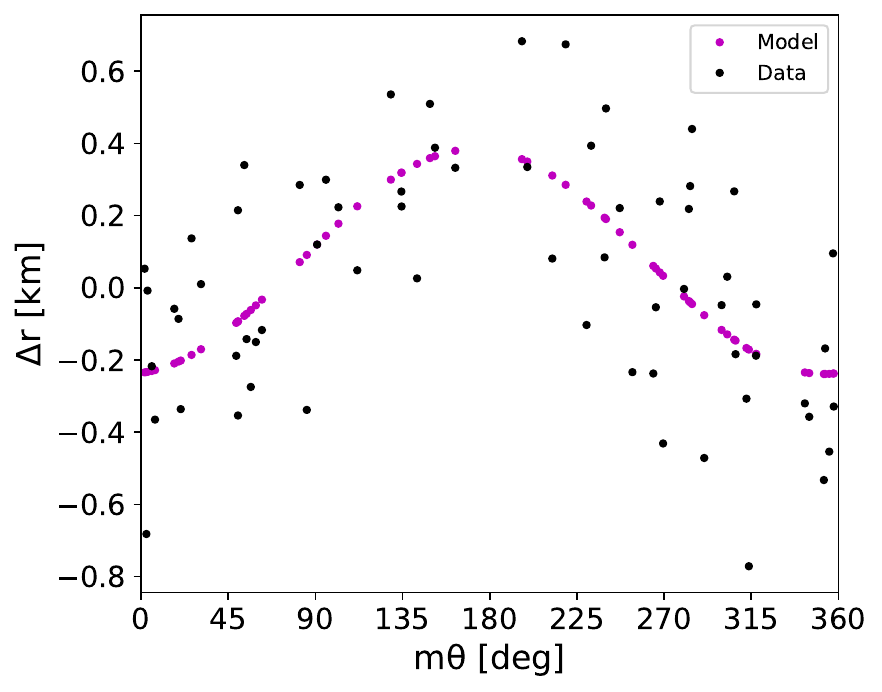}
\caption{The residual radial positions of the $\eta$ ring ($\Delta r$) as a function of pattern phase ($m\theta$) computed using the $m=-17$ pattern with the speed (1232.042$^\circ$/day) that gives the lowest RMSD score. Black points show the observational data, while the magenta points show the corresponding best-fit model predictions.}

\label{fig:Residuals}
\end{figure}

Figure~\ref{fig:Narrow_-17} shows the initial scans over pattern speed of the RMSD score and amplitude for the  H$_{-17}$ mode. These plots show a clear minimum in the RMSD score and maximum in the amplitude at a pattern speed of 1232.042$\pm$ 0.0021$^{\circ}$/day, where the uncertainty is based on the width of the minimum in the RMSD. Additionally, no other solution in this range exhibits similar values for these statistics. Considering a much broader range of $\pm10^{\circ}$/day in pattern speed  reveals that this solution remains the one with the minimum RMSD (see Figure~\ref{fig:Wide_-17}), and that both the RMSD score and amplitude of this solution are clear outliers of their overall distributions \cite[see Figure~\ref{fig:hist}, compare with similar distributions in ][]{French_2024}. However, this wider scan also reveals a solution with a slightly larger amplitude at a pattern speed of 1236.357$^{\circ}$/day.
This second solution could be used to argue that H$_{-17}$ is the result of a chance alignment of random position variations.
However, this second solution also has a pattern speed more than 40 times further away from the expected value, which means the likelihood the candidate signal occurs only about 0.1$^{\circ}$/day from that value is roughly 2\%, which is likely conservative because there are no other solutions with comparable RMSD values in the wider scan.
In addition, the radius residuals follow a sensible sinusoidal pattern (see Figure \ref{fig:Residuals}), so this solution does not appear to be driven by the chance alignment of a few data points. The best-fit amplitude of this pattern is 0.311$\pm$ 0.048 km , which is about half the amplitude of the $m=3$ pattern identified in \citet{Chancia_2017} and \citet{French_2024} (noted in Table~\ref{tab:removed_modes}). Based on these considerations, we conclude that this is worth considering as a potential real pattern in the rings.

\begin{deluxetable}{cc}[h!]
\tablewidth{0pt}
\caption{Properties of the candidate normal-mode signal in the $\eta$ ring
\label{tab:Canadits_PS}}
\tablehead{
\colhead{} & \colhead{$\eta$ Ring} 
}
\startdata
Mode& -17 \\
Pattern speed $\left[\frac{^{\circ}}{day}\right]$& 1232.0416 $\pm$ 0.0021 \\
Amplitude [km] & 0.311 $\pm$ 0.048  \\
Phase $^{\circ}$ &  20.7 $\pm$ 0.47\\
Resonant semi-major axis ($a_{res}$) [km]& 47178.845\\
Ring semi-major axis ($a_{ring}$) [km]& 47176.015   \\
$a_{res}-a_{ring}$ [km]& 2.83 $\pm$ 0.033  \\
Object semi-major axis [km] & 45419.267  \\
Mass [kg]& $6.655 \times 10^{16}$\\
Object radius [km] & 25\\
\enddata
\tablecomments{Fit data for the H$_{-17}$ mode of the $\eta$ ring based on an reference epoch  of UTC Jan 01, 1987 12:00:00, along with the properties needed for a satellite to produce the mode. The size of the satellite was determined by assuming it had a density of water ice ($0.91$ g$/$cm$^{3}$) as this is applicable to the other satellites of the system \citep{French_2024}. The uncertainty in the pattern speed is based on the width of the minimum in the RMSD score, and the uncertainties on the other parameters are based on the errors in the best-fit solution.}
\end{deluxetable}

\section{Discussion} \label{sec:discussion}

If we assume that the H$_{-17}$ signal is a real structure within the ring, then this pattern could potentially be produced through three processes: a spontaneous normal modes in the ring, a resonances with orbiting moons, or a resonances with planetary normal modes. Spontaneous normal modes within the rings are unlikely because the resonant semi-major axis falls almost 2 km outside the outer edge of the ring, whereas spontaneous normal modes in rings typically have resonant radii within the rings \citep{French_2024}. 
Meanwhile, resonances with orbiting moons are unlikely because there are no resonances with any of the known moons that would produce the candidate pattern, and any undiscovered moons would probably not be able to produce signals with the observed amplitudes. Table~\ref{tab:Canadits_PS} provides estimates of the semi-major axis and mass of the satellite needed to produce the candidate signal.
Producing our candidate would require an object orbiting near the $\beta$ ring with a mass of order 10$^{17}$ kg, which would correspond to a satellite approximately the same size as Cordelia or Ophelia ($\sim$25 km in radius) assuming the object's density is similar to that of water ice  (0.91 g/cm$^{3}$), which is comparable to the densities of those moons \citep{Chancia_2017, French_2024}.
An object of this size would have already been seen in the Voyager images. Such a massive object would also be incompatible with the anomalous ring precession of the $\alpha$ and $\beta$ rings noted in Figures $34$ and $35$ in \textcite{French_2024}. 

This leaves planetary normal modes as the most likely potential explanation for this pattern. 
Recent predictions from both \textcite{AHearn_2022} and \textcite{Mankovich_2025} indicate that resonances with  $\ell=|m|=17$ f-modes in the planet should fall near the $\eta$ ring. The observed pattern speed noted in Table \ref{tab:Canadits_PS} falls within the range of predicted pattern speeds for the $\ell=|m|=17$ normal mode computed by \textcite{AHearn_2022}, which range from $(1224.3^{+00.0}_{-23.4})^{\circ}$/day to $(1249.4^{+00.0}_{-24.2})^{\circ}$/day for the various models they considered. The pattern speed of this mode also falls within the range of models illustrated in Figures 5 and 6 of \textcite{Mankovich_2025}. 

While the $H_{-17}$ pattern having a pattern speed consistent with theoretical predictions is encouraging, the limited signal-to-noise and coverage of the occultation data means that it is challenging to rigorously prove it is a real signal and not a random alignment.

This also makes it difficult to independently define any limit of detectable normal-mode signals within the other rings. Note that in Figure \ref{fig:TRIP_RMSD_AMP} each of the rings has a different average RMSD score. At the moment, it is not clear if these differences are because there are still undetected structures in the rings or because of inaccuracies in the measurements themselves.
However, since the H$_{-17}$ pattern in the occultation data is both the strongest signal and has a pattern speed consistent with theoretical predictions, we regard it as the most viable candidate for a pattern in the rings generated by a resonance with a planetary normal mode at this time.
The best way to improve this situation is to add more data, which may be possible in the coming years as Uranus is poised to cross the galactic plane allowing for more ground based occultation opportunities \citep{French_Souami_2023}. There is also the option of  using improved interior models to predict what other signals should be found within the rings and searching explicitly for those signals, but this could lead to a confirmation bias and consequentially miss real unpredicted signals. A Uranus orbiter mission may eventually provide the best means of identifying planetary normal modes within the Uranian ring system.

\section{Acknowledgments} \label{sec:acknowledgments}
The authors of this paper would like to acknowledge and thank the following individuals for there useful conversations and discussions, including P. Nicholson, C. Mankovich, M. Marley and our two anonymous reviewers. We thank the Ring-Moon Systems Node of the Planetary Data System (PDS) for archiving the occultation data used in this paper. Lastly, we thank NASA for their support via Solar System Workings grant 80NSSC21K1865.

\bibliography{Paper_Citations}{\nocite{*}}
\bibliographystyle{aasjournalv7}

\section{Appendix} \label{sec:appendix}

\begin{deluxetable}{ccccc}[h!]
\tablewidth{0pt}
\caption{Full Data Set}
\label{tab:data_used}
\tablehead{
\colhead{\texttt{ring\_index}}&\colhead{\texttt{imem}}&\colhead{\texttt{occ\_name}}&\colhead{\texttt{obs}}&\colhead{\texttt{r\_si\_mag}}\\
\colhead{\texttt{anomaly}}&\colhead{\texttt{lambda\_si\_deg}}&\colhead{\texttt{ET\_RIP}}&\colhead{\texttt{dr0}}&\colhead{\texttt{UTC\_CORR}}
}
\startdata
1& -1& U0  1977-03-10&KAS&  41876.993158\\  159.29396&   41.22729& -719863409.48813&    0.08701& 1977 MAR 10 20:24:48.2743\\
 1&  1& U0  1977-03-10&KAS&  41839.383422\\  266.82887&  148.90990& -719858788.86207&   -0.09457& 1977 MAR 10 21:41:48.4111\\
 1& -1& U5  1978-04-10&304&  41876.868193\\  159.03686&   52.98685& -685702420.22368&    0.02998& 1978 APR 10 05:32:49.4070\\
 1&  1& U12 1980-08-15&807&  41831.183189\\  278.18267&   24.06308& -611502553.69149&    0.10152& 1980 AUG 16 00:46:00.2844\\
\dots&  \dots& \dots&\dots&  \dots
\enddata
\tablecomments{Section of data set used in this paper. The full data set can be found at PDS and a machine readable copy of the specific occultations used in this paper will be attached. Column heads are defined as follows, \texttt{ring\_index} indicates which ring the data is associated with in order from the inner rings to the outer where $1$ represents the $6$ ring through $6$ representing the $\eta$ ring. This format matches the naming scheme from \textcite{French_2023}. \texttt{imem} indicates ingress ($-1$) and egress ($1$), \texttt{occ\_name} which indicates the group and date (YYYY-MM-DD) of the occultation, \texttt{obs} is the observatory code, \texttt{r\_si\_mag} is the measured radius of the ring, \texttt{anomaly} is the true anomaly of the  ring at interception, \texttt{lambda\_si\_deg} is the inertial longitude, \texttt{ET\_RIP} is the ring intercept time in ephemeris seconds past J2000, \texttt{dr0} is the difference in radial position compared to the expected ring position, \texttt{UTC\_CORR} is the observed ring event time on Earth.}

\end{deluxetable}

\end{document}